\documentclass[aps,reprint,prd,superscriptaddress,nofootinbib]{revtex4-2}

\usepackage{amsmath,amssymb,amsfonts,mathrsfs,mathtools}

\usepackage{physics}
\usepackage{xcolor}
\usepackage[colorlinks=true,citecolor=blue]{hyperref}
\usepackage{orcidlink}

\newcommand{\Lag}{\mathscr{L}}

\begin{document}

%%%%%%%%%%%%%%%%%%%%%%%%%%%%%%%%%%%%%%%%%%%%%%%%%%%%%%%%%
\title{More on non-Noetherian conformal scalar fields}
%%%%%%%%%%%%%%%%%%%%%%%%%%%%%%%%%%%%%%%%%%%%%%%%%%%%%%%%%

\author{Eloy \surname{Ay\'on-Beato}\,\orcidlink{0000-0002-4498-3147}}
\email{eloy.ayon-beato@cinvestav.mx}
\affiliation{Departamento de F\'{\i}sica, Cinvestav, Av.~IPN 2508, 07360, CDMX, M\'exico}

\author{Borja \surname{Diez}\,\orcidlink{0009-0004-3805-4036}}
\email{borja.diez@cinvestav.mx}
\affiliation{Departamento de F\'{\i}sica, Cinvestav, Av.~IPN 2508, 07360, CDMX, M\'exico}

\author{Mokhtar \surname{Hassaine}\,\orcidlink{0009-0003-3159-5916}}
\email{hassaine@inst-mat.utalca.cl}
\affiliation{Instituto de Matem\'atica, Universidad de Talca, Casilla 747, Talca, Chile }

%%%%%%%%%%%%%%%%%%%%%%%%%%%%%%%%%%%%%%%%%%%%%%%%%%%%%%%%%
\begin{abstract}
%%%%%%%%%%%%%%%%%%%%%%%%%%%%%%%%%%%%%%%%%%%%%%%%%%%%%%%%%
The most general conformally invariant second-order scalar field equation derived from an action principle in four dimensions is known. Among its distinctive features are, on the one hand, a non-Noetherian conformal contribution built from the Gauss--Bonnet density---meaning that although the field equation itself remains conformally invariant, this piece originates from an action that lacks this symmetry---and, on the other hand, a general nonminimal coupling to the Weyl tensor. Here, we introduce a convenient parameterization of this Weyl coupling that makes manifest a subfamily generating new non-Noetherian conformal terms, arising this time from the Weyl tensor rather than the Gauss--Bonnet invariant. As an application, we analyze the full theory for a specific member of this new subfamily and find the first conformal stealth configuration overflying the Schwarzschild black hole, that is, a time-dependent nontrivial conformal scalar field that develops a vanishing energy-momentum tensor and therefore induces no backreaction on the black hole geometry. Such a configuration cannot arise without the new non-Noetherian conformal couplings introduced here.
\end{abstract}
%%%%%%%%%%%%%%%%%%%%%%%%%%%%%%%%%%%%%%%%%%%%%%%%%%%%%%%%%

\maketitle

%%%%%%%%%%%%%%%%%%%%%%%%%%%%%%%%%%%%%%%%%%%%%%%%%%%%%%%%%
\section{Introduction \label{sec:intro}}
%%%%%%%%%%%%%%%%%%%%%%%%%%%%%%%%%%%%%%%%%%%%%%%%%%%%%%%%%

Scalar fields play an important role in modern theoretical physics, particularly in the study of gravity, cosmology, and the fundamental interactions of matter. They provide a natural framework for extending General Relativity and exploring possible modifications of the gravitational dynamics. Among the different scalar-field models, conformally coupled scalar fields have attracted considerable attention because of their rich mathematical structure and their inherent connection with conformal symmetry. A symmetry achieved thanks to the nonminimal coupling between the scalar field and the spacetime curvature, which turns its distinctive feature and introduces an interesting interplay between matter and geometry. This makes conformally coupled scalar fields notably relevant in the study of exact solutions of Einstein's equations, particularly regarding black hole configurations \cite{Bocharova:1970skc, Bekenstein:1974sf, Martinez:2002ru}.

A distinguished class of solutions that have become iconic in theories with nonminimal couplings to gravity are the gravitational stealths. Originally proposed in Ref.~\cite{Ayon-Beato:2004nzi}, these are defined as nontrivial solutions to the matter field equations that produce no backreaction on a given gravitational background because their energy-momentum tensor vanishes identically on that geometry. For a scalar field with a time-dependent profile, the stealth configuration is said to overfly the background without being gravitationally detected \cite{Ayon-Beato:2004nzi}. In other words, although the scalar field is non-constant and dynamically nontrivial, the vanishing of its energy-momentum tensor allows the preexisting spacetime content to remain an exact solution of the corresponding gravitational equations. This remarkable property arises from precise cancellations among the various contributions to the energy-momentum tensor, particularly those originating from the minimal and nonminimal sectors of the theory. In some cases, these cancellations can be understood in terms of BPS equations emerging directly from the structure of the energy-momentum tensor \cite{Hassaine:2006gz,Diez:2026icq}.

In Horndeski theory~\cite{Horndeski:1974wa}, stealth configurations have appeared in several contexts, sometimes emerging naturally as exact solutions of the field equations rather than being obtained through a dedicated search for stealth behavior. This is particularly interesting for black hole backgrounds, on top of which nontrivial scalar field configurations have been found without explicitly imposing the stealth condition from the outset. Such examples suggest that stealth behavior over black holes can be an intrinsic feature of certain sectors of Horndeski theory rather than merely the outcome of a particular construction (see Refs.~\cite{Ayon-Beato:2004nzi} and \cite{Babichev:2013cya} for examples on the BTZ and Schwarzschild black holes, respectively).

These observations naturally motivate the investigation of black hole stealth configurations beyond the specific framework of Horndeski gravity, particularly in theories where conformal symmetry plays a fundamental role. Indeed, conformal invariance provides a guiding principle for constructing scalar-field interactions with spacetime curvature, by allowing for a broader class of geometrical couplings than those present in the well-known standard theory for a conformally coupled scalar field \cite{Callan:1970ze}. Understanding the extent to which this larger framework can accommodate stealth configurations requires, first, a characterization of the most general conformally invariant scalar-field dynamics.

In this direction, an important advance was made in Ref.~\cite{Ayon-Beato:2023bzp}, where the most general conformally invariant second-order scalar-field equation derivable from an action principle in four spacetime dimensions was established. Its restriction to the case of Horndeski theories was previously studied in~\cite{Fernandes:2021dsb}, but in general, it encompasses a richer dynamics. Remarkably, the resulting equation admits a compact geometrical representation in terms of the following pseudoscalar
{\small 
\begin{equation}\label{eq:CItildeGeneral}
\mathscr{E}=\sqrt{-\tilde{g}}\left(-\frac16\tilde{R}-4\lambda
-\frac\alpha2\tilde{\mathscr{G}}
+h(\tilde{g}^{\mu\nu},\tilde{C}^\alpha_{~\beta\mu\nu})
\right)=0\,.
\end{equation}}%
The geometrical quantities entering this expression are constructed from an auxiliary metric $\tilde{g}$ defined by 
\begin{equation}\label{eq:auxmetric}
\tilde{g}_{\mu\nu}=e^{2\phi}g_{\mu\nu}\,,
\end{equation}
which combines the scalar field $\phi$ with the original spacetime metric $g_{\mu\nu}$, in such a way as to become invariant under the conformal transformation
\begin{equation}\label{eq:ConfTransfExp}
g_{\mu\nu}\mapsto e^{2\omega(x)}g_{\mu\nu},
\qquad
\phi\mapsto\phi-\omega(x)\,.
\end{equation}
Hence, the conformal invariance of Eq.~\eqref{eq:CItildeGeneral} is therefore manifest. The involved geometrical quantities are all second-order, and entail the Ricci scalar associated with the auxiliary metric $\tilde{R}$, while
\begin{equation}\label{eq:GB}
\tilde{\mathscr{G}}
=\tilde{R}^2
-4\tilde{R}_{\alpha\beta}\tilde{R}^{\alpha\beta}
+\tilde{R}_{\alpha\beta\mu\nu}\tilde{R}^{\alpha\beta\mu\nu}\,,
\end{equation}
represents its Gauss--Bonnet invariant. Here, $h$ denotes an arbitrary function of the auxiliary metric and its corresponding Weyl tensor $\tilde{C}^\alpha_{~\beta\mu\nu}$. The parameters $\lambda$ and $\alpha$ are unrestricted real coupling constants. The standard equation for a conformal scalar field \cite{Callan:1970ze} is recovered by setting $\alpha=0$ and $h=0$, together with the exponential parameterization $\Phi=e^\phi$. However, the most general conformal Horndeski sector \cite{Fernandes:2021dsb} is achieved only by fixing $h=0$.

What is known about conformal stealth configurations described by this theory pertains mostly to the standard sector, which is the one that has been studied for a long time~\cite{Callan:1970ze}. The standard conformal scalar fields admits stealth configurations on spacetimes as diverse as Minkowski~\cite{Ayon-Beato:2005yoq} and (A)dS~\cite{Ayon-Beato:SAdS}, the BTZ black hole~\cite{Ayon-Beato:2004nzi}, arbitrary FLRW cosmologies~\cite{Ayon-Beato:2013bsa}, and anisotropic holographic backgrounds~\cite{Ayon-Beato:2015qfa}. Recently, the so-called gravitational Cheshire effect on Minkowski spacetime has been extended to the broader Horndeski sector \cite{Ayon-Beato:2024xgp}.

Despite the above remarkable diversity of backgrounds, the impossibility of supporting standard conformal stealths on the Schwarzschild black hole has long been recognized \cite{RicardoPrivate} (see Ref.~\cite{Erices:2024iah} for a recent thorough study). The inclusion of the original non-Noetherian conformal sector alone \cite{Fernandes:2021dsb,Ayon-Beato:2023bzp}, a.k.a.\ the Horndeski sector, does not circumvent this restriction; as we review later, the existence of stealth configurations requires the Gauss--Bonnet density of the underlying geometry to vanish. This imposes a geometric obstruction that excludes vacuum backgrounds with nonvanishing Gauss--Bonnet density, as the Schwarzschild spacetime. Such a limitation stands in sharp contrast with other second-order scalar-tensor theories, in which stealth configurations on the Schwarzschild black hole have been successfully constructed \cite{Babichev:2013cya,Minamitsuji:2018vuw}. This is all the more puzzling since, a priori, nothing relates the conformal symmetry of the scalar field equation to the Schwarzschild geometry. That the simplest black hole of General Relativity should resist precisely the conformal theories therefore appears as a genuine curiosity, which calls for a deeper understanding.

These observations motivate a closer examination of the dependence on the Weyl tensor in the general conformal equation \eqref{eq:CItildeGeneral}. In Ref.~\cite{Ayon-Beato:2023bzp}, a parameterization of this dependence was introduced to make the underlying variational structure of the theory more transparent. However, this parametrization does not exhaust the full range of admissible contributions. One of the purposes of this work is therefore to revisit this sector and develop a definitive more general parameterization that fully accounts for the freedom associated with the Weyl tensor. As we shall demonstrate, this encompasses additional non-Noetherian conformal contributions that play a crucial role in overcoming the aforementioned geometrical obstruction. This makes it possible to construct a conformal stealth configuration on a black-hole background, concretely the Schwarzschild spacetime, that was inaccessible within the restricted class of conformal theories studied so far.

The remainder of this paper is organized as follows. In Sec.~\ref{sec:new contribution}, we parametrize the dependence of the general second-order conformal equation \eqref{eq:CItildeGeneral} on the Weyl tensor. In Sec.~\ref{sec:homotopy}, we use this parametrization to complete, via the Volterra homotopy formula, the action principle describing non-Noetherian conformal scalar fields. Sec.~\ref{sec:dNNCSF} is devoted to describe the theory of a doubly non-Noetherian conformal scalar field, emphasizing its full field equations as well as the associated constraints. In Sec.~\ref{sec:the stealth}, we analyze the geometric obstruction to the existence of stealths that follows from these constraints, show how the new non-Noetherian conformal terms circumvent it, and obtain the first conformal stealth configuration overflying the Schwarzschild black hole. Finally, in Sec.~\ref{sec:discussion}, we discuss the main results and comment possible directions for future work.

%%%%%%%%%%%%%%%%%%%%%%%%%%%%%%%%%%%%%%%%%%%%%%%%%%%%%%%%%
\section{A proper Weyl parameterization 
\label{sec:new contribution}}
%%%%%%%%%%%%%%%%%%%%%%%%%%%%%%%%%%%%%%%%%%%%%%%%%%%%%%%%%

Since the general nonminimal couplings involving the Weyl tensor can arise in any spacetime dimension in which such traceless tensor is nontrivial, we aim to provide a general characterization of these contributions for arbitrary dimensions $D\geq 4$. Throughout this analysis, we assume that the conformal transformations~\eqref{eq:ConfTransfExp} retain their form in higher dimensions, so that the definition of the auxiliary metric~\eqref{eq:auxmetric} remains unchanged. The familiar dimension dependence of the conformal weight of a scalar field is then recovered by generalizing its exponential formulation to $\Phi=e^{(D-2)\phi/2}$.

To develop a systematic parameterization of the Weyl-dependent contributions, let us introduce the following Euler linear first-order differential operator
\begin{equation}
\mathscr{O}\equiv
\tilde{g}^{\alpha\beta}
\frac{\partial}{\partial\tilde{g}^{\alpha\beta}}
-\frac{D}{2}\,.
\end{equation}
Acting on the arbitrary function of the auxiliary Weyl tensor appearing in~\eqref{eq:CItildeGeneral}, this operator generates another arbitrary function with the same functional dependence. We may therefore write
\begin{equation}
\mathscr{O}(h)=H(\tilde{g}^{\mu\nu},
\tilde{C}^\alpha_{~\beta\mu\nu})\,.
\end{equation}
This observation allows us to recast $h$ as a solution of an inhomogeneous linear first-order partial differential equation, with an arbitrary source $H$. Its general solution can consequently be decomposed into the superposition of the most general solution of the associated homogeneous equation and a particular solution of the inhomogeneous one, namely
\begin{equation}
h=h^{(D/2)}+h_{\text{I}}\,.
\end{equation}

The homogeneous contribution satisfies
\begin{equation}
\mathscr{O}(h^{(D/2)})=0\,,
\end{equation}
and therefore corresponds to the most general scalar constructed from the conformally invariant components of the Weyl tensor, $\tilde{C}^\alpha_{~\beta\mu\nu}$, that is homogeneous of degree $D/2$ in the auxiliary inverse metric $\tilde{g}^{\mu\nu}$. A familiar example in four dimensions is the quadratic Weyl invariant,
\begin{equation}\label{eq:Weyl_square}
\tilde{W}^{(2)}\equiv
\tilde{g}^{\gamma\beta}\tilde{g}^{\rho\nu}
\tilde{C}^\alpha_{~\gamma\mu\rho}
\tilde{C}^\mu_{~\nu\alpha\beta}\,,
\end{equation}
which is algebraically homogeneous of degree two in the inverse metric.\footnote{An explicit representation of the full set of homogeneous contributions will be provided in the accompanying paper~\cite{Ayon-Beato:2026c}, where the tools required for their complete characterization will be developed.}

As for the inhomogeneous contribution, it can be conveniently expressed in terms of an arbitrary function $f$ with the same dependence on the auxiliary metric and Weyl tensor, but without the restriction of being homogeneous of degree $D/2$ in the inverse metric. In particular, we can write
\begin{equation}
h_{\text{I}}=\mathscr{O}(f)\,.
\end{equation}
Combining both contributions, we arrive at the following general parameterization of the arbitrary Weyl dependence in any dimension
\begin{equation}\label{eq:Weyl_subd}
h=h^{(D/2)}
+\tilde{g}^{\alpha\beta}
\frac{\partial f}{\partial\tilde{g}^{\alpha\beta}}
-\frac{D}{2}f\,.
\end{equation}
Here, both $h^{(D/2)}$ and $f$ are constructed from the auxiliary Weyl tensor and the inverse auxiliary metric. The former is the most general scalar that is algebraically homogeneous of degree $D/2$ in $\tilde{g}^{\mu\nu}$, whereas the latter is an otherwise arbitrary function that does not satisfy this homogeneity condition. It is worth emphasizing that the parameterization introduced in Ref.~\cite{Ayon-Beato:2023bzp} accounts only for the inhomogeneous contribution. As we shall demonstrate in the next section, the homogeneous contribution introduced here is equally important, since the action principles associated with the two contributions lead to fundamentally different conformal behaviors.

%%%%%%%%%%%%%%%%%%%%%%%%%%%%%%%%%%%%%%%%%%%%%%%%%%%%%%%%%
\section{Weyl actions from homotopy formula \label{sec:homotopy}}
%%%%%%%%%%%%%%%%%%%%%%%%%%%%%%%%%%%%%%%%%%%%%%%%%%%%%%%%%

To derive the general conformal equation~\eqref{eq:CItildeGeneral}, Ref.~\cite{Ayon-Beato:2023bzp} appealed to the inverse problem of the calculus of variations~\cite{Helmholtz:1887,Volterra:1913,Olver:1993}. Concretely, the Helmholtz conditions, which guarantee that a system of differential equations arises from a variational principle, were fully integrated for a general conformally invariant second-order equation. A key result of Volterra's theorem is that for any system $\mathscr{E}=0$ satisfying the Helmholtz conditions for fields $\phi$, the corresponding action functional can be straightforwardly constructed via the homotopy formula~\cite{Volterra:1913,Olver:1993}
\begin{equation}\label{eq:HomotopyFormula}
S[\phi]=\!\int\!\dd^Dx\,\phi\!\int_0^1\!\dd s \eval{\mathscr{E}}_{\phi\,=\,s \phi}\,.
\end{equation}
This approach was used in Refs.~\cite{Fernandes:2021dsb,Ayon-Beato:2023bzp} to obtain the action principles for the first contributions to the general conformal equation~\eqref{eq:CItildeGeneral}. Here, we focus exclusively on the last nonminimal Weyl couplings, which are split according to the decomposition~\eqref{eq:Weyl_subd}. Applying the homotopy formula~\eqref{eq:HomotopyFormula} first to the homogeneous contribution yields
\begin{align}
S_h[\phi]&=\!\int\!\dd^Dx\,\phi\!\int_0^1\!\dd s \! \eval{\sqrt{-\tilde{g}}\, h^{(D/2)}(\tilde{g}^{\mu\nu},\tilde{C}^\alpha_{~\beta\mu\nu})}_{\phi\,=\,s\phi} \notag\\
&= \!\int\!\dd^Dx\,\phi\!\int_0^1\!\dd s\,\sqrt{-g}e^{D s\phi} h^{(D/2)}(e^{-2s\phi}g^{\mu\nu},C^\alpha_{~\beta\mu\nu}) \notag\\
&= \!\int\!\dd^Dx\,\sqrt{-g}\, h^{(D/2)}(g^{\mu\nu},C^\alpha_{~\beta\mu\nu})\phi\!\int_0^1\!\dd s\, \notag\\
&= \!\int\!\dd^Dx\,\sqrt{-g}\, h^{(D/2)}(g^{\mu\nu},C^\alpha_{~\beta\mu\nu})\phi\,.
\label{eq:SnNfromHom}
\end{align}
In the second equality, we used the definition of the auxiliary metric~\eqref{eq:auxmetric} together with the conformal invariance of the Weyl tensor, while the third equality follows from the $(D/2)$-homogeneity of $h^{(D/2)}$ with respect to the inverse metric. The resulting action~\eqref{eq:SnNfromHom} is not itself conformally invariant. Indeed, under the finite conformal transformations~\eqref{eq:ConfTransfExp}, the action changes by
\begin{equation}
\Delta_\omega S_h = - \!\int\!\dd^Dx\,\sqrt{-g}\, h^{(D/2)}(g^{\mu\nu},C^\alpha_{~\beta\mu\nu})\omega\,.
\end{equation}
The above displays that the difference of the action expressed in two different conformal frames is nontrivial. However, it is independent of $\phi$, explaining why the variation of the action with respect to the scalar field remains conformally invariant even though the action itself is not; a property first noted by Fernandes in Ref.~\cite{Fernandes:2021dsb} for the non-Noetherian conformal term constructed from the Gauss--Bonnet density. Thus, the homogeneous sector yields new non-Noetherian conformal couplings built directly from the Weyl tensor.

Applying the homotopy formula~\eqref{eq:HomotopyFormula} to the second, inhomogeneous Weyl nonminimal coupling in~\eqref{eq:Weyl_subd} gives
\begin{align}
S_\text{I}[\phi]&=\!\int\!\dd^Dx\,\phi\!\int_0^1\!\dd s \! \eval{\sqrt{-\tilde{g}}\, \mathscr{O}(f)}_{\phi\,=\,s\phi} \notag\\
&=-\frac12 \!\int\!\dd^Dx\!\int_0^1\!\dd s \, \dv{s}\!\left(\!\!\eval{\sqrt{-\tilde{g}}\, f(\tilde{g}^{\mu\nu},\tilde{C}^\alpha_{~\beta\mu\nu})}_{\phi\,=\,s\phi}\right) \notag\\
&=-\frac12 \!\int\!\dd^Dx \sqrt{-\tilde{g}}\, f(\tilde{g}^{\mu\nu},\tilde{C}^\alpha_{~\beta\mu\nu}) + \cdots \,,\label{eq:SI}
\end{align}
where the ellipsis denotes discarded $\phi$-independent terms that do not contribute to the scalar field equation. Since the relevant part of~\eqref{eq:SI} is expressed entirely in terms of the auxiliary metric~\eqref{eq:auxmetric}, it defines a genuine conformally invariant action. In contrast to the homogeneous sector, this term therefore represents a Noetherian conformal nonminimal coupling to the Weyl tensor.

Combining both Weyl-dependent contributions, the homotopy formula yields the total action
\begin{align}
S[\phi,g]&=\!\int\!\dd^Dx\sqrt{-g} \, 
h^{(D/2)}(g^{\mu\nu},C^\alpha_{~\beta\mu\nu})\phi 
\notag \\
&\phantom{=}\ 
- \frac{1}{2}\!\int\!\dd^Dx\sqrt{-\tilde{g}} \, f(\tilde{g}^{\mu\nu},\tilde{C}^\alpha_{~\beta\mu\nu})\,,
\label{eq:fullWeylAction}
\end{align}
where we explicitly display the dependence on the spacetime metric $g_{\mu\nu}$, which is required to compute the energy-momentum tensor. Varying the action~\eqref{eq:fullWeylAction} with respect to $\phi$ reproduces the second-order Weyl contributions~\eqref{eq:Weyl_subd} to the general conformally invariant equation~\eqref{eq:CItildeGeneral}. However, as was already pointed out in Ref.~\cite{Ayon-Beato:2023bzp}, varying with respect to the metric generally induces higher-derivative contributions to the energy-momentum tensor.

To illustrate the physical significance of this new non-Noetherian conformal Weyl terms, and their role in the existence of conformal stealths on the Schwarzschild black hole, in the next section we couple to General Relativity the generalized conformal scalar field resulting of considering both kinds of non-Noetherian conformal contributions. For simplicity, we set $f=0$ in the decomposition~\eqref{eq:Weyl_subd} and take the homogeneous function to be given by the Weyl-squared invariant~\eqref{eq:Weyl_square}.

%%%%%%%%%%%%%%%%%%%%%%%%%%%%%%%%%%%%%%%%%%%%%%%%%%%%%%%%%
\section{Doubly non-Noetherian conformal scalar fields \label{sec:dNNCSF}}
%%%%%%%%%%%%%%%%%%%%%%%%%%%%%%%%%%%%%%%%%%%%%%%%%%%%%%%%%

To demonstrate the mechanism allowing conformal stealths, we consider General Relativity coupled to a generalized conformally invariant scalar field, retaining both its Noetherian and doubly non-Noetherian conformal sectors. Since our aim is to isolate the effects of the newly introduced non-Noetherian conformal Weyl coupling, we choose the squared Weyl tensor \eqref{eq:Weyl_square} as a concrete example of a homogeneous contribution to action \eqref{eq:fullWeylAction}, and consistently truncate the Noetherian Weyl sector by setting $f=0$ in \eqref{eq:fullWeylAction}. Furthermore, to make contact with standard conventions in the literature, we adopt the exponential parameterization $\phi=\ln\Phi$, in the conformal equation~\eqref{eq:CItildeGeneral} and its associated action. The dynamics of the resulting theory is then governed by the action
\begin{subequations}\label{eq:action}
\begin{equation}
S[g,\Phi]=\int\dd^4x\sqrt{-g}
\left(\frac{R}{2\kappa}+\Lag_\text{M}\right),
\end{equation}
where the matter Lagrangian density is decomposed as $\Lag_\text{M}\equiv\Lag^{(\lambda)}+\Lag^{(\alpha)}+\Lag^{(\beta)}$, with
\begin{align}
\Lag^{(\lambda)}&=-\left(\frac{1}{2}(\nabla\Phi)^2+\frac{1}{12}R\Phi^2+\lambda\Phi^4\right)\,,\label{eq:S-CCSF}\\
\Lag^{(\alpha)}&=-\frac{\alpha}{2}\left(\log(\Phi)\mathscr{G}-\frac{4}{\Phi^2}G^{\mu\nu}\Phi_\mu\Phi_\nu\right.\notag\\
&\phantom{=}\ \left.-\frac{4}{\Phi^3}(\nabla\Phi)^2\Box\Phi+\frac{2}{\Phi^4}(\nabla\Phi)^4\right)\,,\label{eq:S-nN}\\
\Lag^{(\beta)}&=-\frac{\beta}{2}\log(\Phi)W^{(2)}\,.\label{eq:S-W}
\end{align}
\end{subequations}
Here, $R$ and $G^{\mu\nu}$ denote the Ricci scalar and Einstein tensor, respectively, and $\kappa=8\pi G$ is the gravitational coupling constant. Throughout this work, indices on the scalar field denote successive covariant derivatives, $\Phi_{\mu_1\cdots\mu_p}\equiv\nabla_{\mu_1}\cdots\nabla_{\mu_p}\Phi$, and $(\nabla\Phi)^2\equiv\Phi_\mu\Phi^\mu$ stands for the standard kinetic term, while $W^{(2)}$ is the squared Weyl tensor \eqref{eq:Weyl_square} for the standard metric. Although the Gauss--Bonnet density $\mathscr{G}$ [cf., Eq.~\eqref{eq:GB}] is topological in four dimensions, its nonminimal coupling to the scalar field renders it dynamically nontrivial in the bulk. The three terms in $\Lag_\text{M}$ cleanly separate the standard Noetherian conformal scalar sector~\eqref{eq:S-CCSF}, parameterized by the quartic self-coupling $\lambda$, from the two non-Noetherian conformal sectors governed by the couplings $\alpha$ and $\beta$. The first non-Noetherian sector~\eqref{eq:S-nN} was introduced in Refs.~\cite{Fernandes:2021dsb,Ayon-Beato:2023bzp},\footnote{Its $(1+1)$-dimensional counterpart was studied in Refs.~\cite{Jackiw:2005su,Ayon-Beato:2023lrn}.} whereas the second non-Noetherian sector~\eqref{eq:S-W} is a particular realization of the class derived here, corresponding to $h^{(2)}=-\beta W^{(2)}/2$. The defining feature of both $\Lag^{(\alpha)}$ and $\Lag^{(\beta)}$ is that their contributions to the scalar field equation~\eqref{eq:CItildeGeneral} are conformally invariant, even though their Lagrangian densities themselves are not.

Varying the action~\eqref{eq:action} independently with respect to the metric and the scalar field yields the field equations
\begin{subequations}
\begin{align}
G_{\mu\nu}&=\kappa T_{\mu\nu}\,,\label{eq:eom-g}\\
\Box\Phi-\frac{1}{6}R\Phi&=\left(4\lambda+\frac{\alpha}{2}\tilde{\mathscr{G}}\right)\Phi^3+\frac{\beta}{2\Phi}W^{(2)}\,,\label{eq:KG-equation}
\end{align}
\end{subequations}
respectively, where $\tilde{\mathscr{G}}$ is the Gauss--Bonnet density \eqref{eq:GB} evaluated on the conformally invariant auxiliary metric, which is now written as $\tilde{g}_{\mu\nu}=\Phi^2 g_{\mu\nu}$. Correspondingly, the total energy-momentum tensor splits into three contributions, $T_{\mu\nu}\equiv T_{\mu\nu}^{(\lambda)} + T_{\mu\nu}^{(\alpha)} + T_{\mu\nu}^{(\beta)}$, given explicitly by {\small
\begin{subequations}\label{eq:Tmunus}
\begin{align}
T_{\mu\nu}^{(\lambda)}&=\Phi_\mu\Phi_\nu-g_{\mu\nu}\left(\frac{1}{2}(\nabla\Phi)^2+\lambda\Phi^4\right)\notag\\
&\phantom{=}\
+\frac{1}{6}(g_{\mu\nu}\Box-\nabla_\mu\nabla_\nu+G_{\mu\nu})\Phi^2\,,\\
\frac{1}{\alpha}
T_{\mu\nu}^{(\alpha)}&=-2\frac{(\nabla\Phi)^2}{\Phi^2}G_{\mu\nu} + g_{\mu\kappa}
\delta^{\kappa\rho\beta\eta}_{\nu\gamma\delta\lambda}
R^{\gamma\delta}_{\rho\beta}\mathscr{B}^\lambda_\eta - 4\mathscr{B}_{\mu\gamma}\mathscr{B}_\nu^{\gamma}\notag\\
&\phantom{=}\
+ 2\!\left[2\mathscr{B}_{\mu\nu} - g_{\mu\nu}
\!\left(\mathscr{B}_\rho^\rho + \frac{(\nabla\Phi)^2}{\Phi^2}\right)\right]\!
\left(\mathscr{B}_\lambda^\lambda + \frac{(\nabla\Phi)^2}{\Phi^2}\right) \notag \\
&\phantom{=}\
+ g_{\mu\nu}\!\left( 2\mathscr{B}_{\rho\lambda}\mathscr{B}^{\rho\lambda} - \frac{(\nabla\Phi)^4}{\Phi^4}\right),\\
T_{\mu\nu}^{(\beta)}&=4\beta\left(\nabla^\rho\nabla^\sigma+\frac{1}{2}R^{\rho\sigma}\right)
\left[\log(\Phi)C_{\mu\rho\nu\sigma}\right],
\label{eq:Tmunu_beta}
\end{align}
\end{subequations}}%
where $\delta^{\mu_1...\mu_p}_{\nu_1...\nu_p}=p!\delta^{[\mu_1}_{[\nu_1}\cdots \delta^{\mu_p]}_{\nu_p]}$ denotes the generalized Kronecker delta, and we have defined the auxiliary symmetric tensor
\begin{equation}
\mathscr{B}_{\mu\nu} \equiv \frac{\Phi_{\mu\nu}}{\Phi}
- \frac{2\Phi_\mu\Phi_\nu}{\Phi^2}\,.
\end{equation}

Finally, the diffeomorphism and conformal transformation properties of the matter sector in~\eqref{eq:action} give rise to two off-shell Noether-like identities
\begin{subequations}\label{eq:identities}
\begin{align}
\nabla^\mu T_{\mu\nu}-\Phi_\nu\frac{\delta \Lag_\text{M}}{\delta\Phi}&=0\,,\label{eq:Id1}\\
g^{\mu\nu}T_{\mu\nu}-\Phi\frac{\delta \Lag_\text{M}}{\delta\Phi}&=\frac{\alpha}{2}\mathscr{G}+\frac{\beta}{2}W^{(2)}\,.
\label{eq:geometric-obstruction}
\end{align}
\end{subequations}
Concretely, the identical vanishing of the 
first identity expresses the invariance of the matter action under an infinitesimal diffeomorphism. Its left-hand side arises directly from the chain rule, which allows the zero net change to be decomposed into metric and scalar-field contributions, captured by the divergence of the energy-momentum tensor after integrating by parts and the scalar variational derivative, respectively. By contrast, the right-hand side of the second identity \eqref{eq:geometric-obstruction} encodes the departure of the doubly non-Noetherian conformal sector from infinitesimal Weyl invariance at the level of the action, expressed as an independent combination of the Gauss--Bonnet density $\mathscr{G}$ and the squared Weyl tensor $W^{(2)}$. The left-hand side of \eqref{eq:geometric-obstruction} again follows from the chain rule, but this time the metric change under an infinitesimal conformal transformation is represented by the trace of the energy-momentum tensor, while that of the scalar field is again expressed by its variational derivative.

In the next section, we start analyzing the consequences of identities \eqref{eq:identities} for the existence of conformal stealth configurations, and how the resulting geometrical obstruction can be circumvented by considering a finetuned doubly non-Noetherian conformal scalar field. This allows us to construct the first example of a conformal stealth configuration overflying the Schwarzschild black hole, that is, a time-dependent nontrivial solution to the conformal scalar equation \eqref{eq:CItildeGeneral} on the Schwarzschild background that exerts no backreaction on the black hole geometry because its energy-momentum tensor identically vanishes. The full configuration corresponds to an appropriate extremum of action \eqref{eq:action}.

%%%%%%%%%%%%%%%%%%%%%%%%%%%%%%%%%%%%%%%%%%%%%%%%%%%%%%%%%
\section{The first conformal stealth overflying the Schwarzschild black hole \label{sec:the stealth}}
%%%%%%%%%%%%%%%%%%%%%%%%%%%%%%%%%%%%%%%%%%%%%%%%%%%%%%%%%

We show in this section that although the new non-Noetherian conformal contributions introduce higher-curvature terms through their dependence on the Weyl tensor \eqref{eq:Tmunu_beta}, their inclusion enlarges the space of admissible solutions. In particular, they provide a mechanism for overcoming the geometric obstruction associated with the previously known non-Noetherian sector~\cite{Fernandes:2021dsb,Ayon-Beato:2023bzp}. More specifically, choosing the squared Weyl tensor~\eqref{eq:Weyl_square} as the homogeneous contribution to the action~\eqref{eq:fullWeylAction}, as is done in the previous section, allows the two geometric obstructions to cancel each other on Ricci-flat backgrounds, provided that an appropriate relation between their coupling constants is imposed. We begin by reviewing this issue.

The key is applying identities~\eqref{eq:identities} to a candidate stealth configuration. This yields two immediate consequences: first, a nontrivial scalar profile, $\Phi_\nu\ne0$, with a zero total energy-momentum tensor, automatically satisfies the scalar field equation~\eqref{eq:KG-equation} as directly follows from~\eqref{eq:Id1}. Second, taking this into account in the second identity~\eqref{eq:geometric-obstruction} reveals a geometric obstruction to the existence of non-Noetherian conformal stealths; namely admissible backgrounds must satisfy
\begin{equation}\label{eq:Obstruction}
\alpha\mathscr{G}+\beta W^{(2)}=0\,.
\end{equation}
This condition explains why the original non-Noetherian conformal theory~\cite{Fernandes:2021dsb,Ayon-Beato:2023bzp}, when the new Weyl coupling is turned off ($\beta=0$), cannot support stealth solutions on backgrounds with a nonvanishing Gauss--Bonnet density, such as the Schwarzschild black hole. Conversely, considering a doubly non-Noetherian conformal scalar field, and appealing to the four-dimensional curvature identity
\begin{equation}\label{eq:CritGrav}
\mathscr{G}-W^{(2)}
    =\frac{2}{3}\left(R^2-3R_{\mu\nu}R^{\mu\nu}\right),
\end{equation}
we see that choosing
\begin{equation}
\alpha=-\beta
\end{equation}
causes the geometric obstruction~\eqref{eq:Obstruction} to vanish identically on any Ricci-flat spacetime. Such backgrounds therefore become viable candidates to support conformal stealth solutions, provided the remaining field equations can also be solved. We focus our attention on that in the remainder of the section.

Motivated by the above possibility to support such solutions, we seek for a conformal stealth overflying the historically and conceptually most relevant nontrivial Ricci-flat spacetime, which is undoubtedly the Schwarzschild black hole \cite{Schwarzschild:1916uq} and whose line element is given by
\begin{equation}\label{eq:ds-Shwarzschild}
\dd s^2=-F(r)\dd t^2+\frac{\dd r^2}{F(r)}+r^2\dd\Omega^2\,, \quad  F(r)=1-\frac{2m}{r}\,,
\end{equation}
where $\dd\Omega^2=\dd\theta^2+\sin^2\!\theta\,\dd\varphi^2$ denotes the metric on the unit two-sphere and $m$ is the ADM mass. For the scalar field, we adopt the most general ansatz compatible with spherical symmetry, allowing for both temporal and radial dependence,
\begin{equation}
    \Phi=\Phi(t,r)\,.
\end{equation}

With the gravitational background fixed, the left-hand side of Einstein's equations~\eqref{eq:eom-g} vanishes identically. Finding a stealth configuration therefore reduces to determining nontrivial scalar profiles for which the total energy-momentum tensor also vanishes identically. To simplify this task, we perform the field redefinition
\begin{equation}\label{eq:sigma}
\Phi=\frac1\sigma\,,
\end{equation}
which has proven effective in earlier studies of conformal stealths~\cite{Ayon-Beato:2005yoq,Ayon-Beato:2024xgp} and reflects the conformal weight of the scalar field. In terms of $\sigma$, the components of the energy-momentum tensor become more compact, though they remain highly nonlinear, and a general integration strategy for the full stealth system remains elusive. Nevertheless, the mixed component simplifies substantially to
\begin{align}\label{eq:Trt-S}
T^r_{t}&=\frac{1}{3\sigma^3}\!\left[
\!\left(\!S - \frac{24\beta F^2}{r}\sigma\sigma_r\!\right)\! \sigma_{tr}+\frac{F-1}{2rF}S\sigma_t\right]\!=0\,,
\end{align}
where we have defined
\begin{equation}\label{eq:S}
S \equiv -12\beta\left(\sigma_t^2-F^2\sigma_r^2\right)+F\,,
\end{equation}
and the subscripts of $\sigma$ denote its partial derivatives. In the flat-space limit $F(r)\to1$, Eq.~\eqref{eq:Trt-S} factorizes into two branches: one admitting an additively separable solution for $\sigma(t,r)$, which characterizes standard conformal stealths~\cite{Ayon-Beato:2005yoq}, and another governed by a first-order nonlinear PDE originating purely from the non-Noetherian coupling, which recently gave rise to novel stealths on Minkowski space~\cite{Ayon-Beato:2024xgp}. Here, no such factorization occurs, precluding a direct application of those earlier integration methods.

Because separable ans\"atze have repeatedly played a central role in constructing stealth solutions across various theories and backgrounds (see, e.g., Refs.~\cite{Ayon-Beato:2004nzi,Ayon-Beato:2005yoq,Ayon-Beato:SAdS,Ayon-Beato:2013bsa,Babichev:2013cya,Ayon-Beato:2015qfa,Ayon-Beato:2015mxf,Charmousis:2019vnf,Ayon-Beato:2024xgp,Erices:2024iah}), it is natural to test an additively separable profile for the redefinition,
\begin{equation}
    \sigma(t,r)=T(t)+R(r)\,.
\end{equation}
Since $\sigma_{tr}=0$ in this case, the mixed component \eqref{eq:Trt-S} vanishes for an overflying configuration, $\sigma_t\ne 0$, only if
\begin{equation}
S=-12\beta\left[(\dot{T})^2-F^2(R')^2\right]+F=0\,.
\end{equation}
Separating variables yields
\begin{equation}
12\beta (\dot{T})^2=F\left[12\beta F(R')^2+1\right]=\text{const.}\equiv q\,,
\end{equation}
where $q$ is a separability constant. Integrating each side gives
\begin{subequations}
\begin{align}
T(t)&=\sqrt{\frac{q}{12\beta}}\,t\,, \\
R(r)&=\frac{1}{\sqrt{12\beta}}
\int\frac{\sqrt{q-F(r)}}{F(r)}\dd r\,,\label{eq:sep_solR}
\end{align}
\end{subequations}
up to additive integration constants, which can be absorbed into a time translation. The relative signs of the square roots are fixed using the parity symmetry, $\Phi\mapsto-\Phi$, of action~\eqref{eq:action} and the staticity, $t\mapsto-t$, of the background~\eqref{eq:ds-Shwarzschild}.

Substituting these expressions into the remaining components of the energy-momentum tensor gives
\begin{subequations}
\begin{align}
T^t{}_{t}&=T^r{}_{r}=\frac{q-1}{3r^2\sigma^2}-\frac{48\beta\lambda+1}{48\beta\sigma^4}\,,\\
T^\vartheta{}_{\vartheta}&=T^\varphi{}_{\varphi}=-\frac{48\beta\lambda+1}{48\beta\sigma^4}\,.
\end{align}
\end{subequations}
All components of the energy-momentum tensor therefore identically vanish when
\begin{equation}
\label{const}
    q=1\,,\qquad \lambda\beta=-\frac{1}{48}\,,
\end{equation}
while the scalar equation~\eqref{eq:KG-equation} holds automatically by virtue of the identity~\eqref{eq:Id1}. 

Inserting the Schwarzschild metric function~\eqref{eq:ds-Shwarzschild} with $q=1$ and evaluating the radial integral \eqref{eq:sep_solR} explicitly, we obtain the desired stealth configuration. In summary, the first conformal stealth overflying the Schwarzschild black hole~\eqref{eq:ds-Shwarzschild} is given by
\begin{subequations}
\begin{align}
\Phi(t,r)&=\frac{\sqrt{12\beta}}{t+2\sqrt{2mr}+2m\log\left|\dfrac{\sqrt{r}-\sqrt{2m}}{\sqrt{r}+\sqrt{2m}}\right|}\,,\\
\alpha&=-\beta\,,\qquad \lambda\beta=-\frac{1}{48}\,,
\end{align}
\end{subequations}
with $\beta>0$ so that the scalar field is real. 
%Note that the scalar field solution vanishes at the horizon $r\to 2m$. 

%%%%%%%%%%%%%%%%%%%%%%%%%%%%%%%%%%%%%%%%%%%%%%%%%%%%%%%%%
\section{Discussion}\label{sec:discussion}
%%%%%%%%%%%%%%%%%%%%%%%%%%%%%%%%%%%%%%%%%%%%%%%%%%%%%%%%%

In this work, we have introduced a new class of non-Noetherian conformally invariant scalar-tensor couplings constructed directly from the Weyl tensor. Our starting point is the most general second-order, conformally invariant scalar field equation in four dimensions that can be derived from an action principle, Eq.~\eqref{eq:CItildeGeneral}, obtained in \cite{Ayon-Beato:2023bzp}. This equation involves arbitrary couplings to the Weyl tensor. We first introduce a suitable parameterization of these couplings, splitting them into a homogeneous and an inhomogeneous part according to their dependence on the metric. We then use the Volterra homotopy formula to integrate the Weyl-dependent sector and obtain the corresponding covariant action.  The inhomogeneous piece yields a standard Noetherian conformal coupling. The homogeneous piece behaves differently since it produces a genuinely non-Noetherian conformal term in the action. Under Weyl rescalings, this term changes by an amount that does not depend on the scalar field. The conformal invariance of the action is therefore broken, while the scalar field equation remains conformally invariant. This new mechanism is similar to the one already found for the coupling to the Gauss--Bonnet density \cite{Fernandes:2021dsb,Ayon-Beato:2023bzp}. Crucially, this new coupling modifies the conformal trace identity~\eqref{eq:geometric-obstruction}. Indeed, when the squared Weyl tensor is chosen as the homogeneous Weyl coupling, it supplements the Gauss--Bonnet term, giving rise to a doubly generated geometric obstruction to the existence of conformal stealths. Choosing the two non-Noetherian conformal coupling constants to be opposite, their contributions cancel each other on any Ricci-flat geometry, which removes the obstruction that previously prevented the Gauss--Bonnet non-Noetherian conformal theory from supporting stealth configurations on vacuum black holes. Exploiting this cancellation, we construct the first exact conformal stealth overflying the Schwarzschild black hole.

It is also instructive to understand the role of the algebraic constraint relating the quartic self-interaction coupling and the new non-Noetherian Weyl coupling~\eqref{const}. Rather than being an accidental fine-tuning, this relation may define a Bogomolny-type critical point of the theory. It would be interesting to investigate this more carefully, since this kind of restriction seems to happen frequently when searching for stealth solutions~\cite{Ayon-Beato:2024xgp}.

Finally, it is natural to ask whether this construction can be extended to the Kerr black hole. Since the Kerr metric is also Ricci-flat, the cancellation between the Gauss--Bonnet and Weyl-squared contributions holds there as well, and the geometric obstruction is still removed. However, the construction of a conformal stealth overflying the Kerr black hole is a much harder task, which nevertheless deserves to be undertaken. A useful guide in this direction is provided by a key property of our Schwarzschild stealth, namely, that the vanishing of the quantity \eqref{eq:S} encoding the existence of a separable stealth is equivalent to find a separable solution of the equation $(\nabla\sigma)^2=-1/(12\beta)$. This is precisely the property underlying the stealth Kerr solutions of DHOST theories, where the scalar field is built from the well-known separable solution to the Hamilton--Jacobi equation on the Kerr geometry \cite{Charmousis:2019vnf}, and this suggests looking for a Kerr conformal stealth along similar lines.

A second natural extension concerns Einstein spacetimes with a nonvanishing cosmological constant, such as Schwarzschild-(A)dS or Kerr-(A)dS. On an Einstein manifold, the difference between the Gauss--Bonnet density and the squared Weyl tensor \eqref{eq:CritGrav} no longer vanishes and leaves, in the conformal trace obstruction \eqref{eq:Obstruction}, a constant residual term proportional to the square of the cosmological constant. This constant obstruction could be potentially compensated, without spoiling the conformal invariance of the scalar equation, by including some of the remaining Weyl non-Noetherian conformal couplings. We leave the exploration of these possibilities for future work.

\begin{acknowledgments}
We would like to thank Pedro S\'anchez for useful discussions. The work of M.H.\ is partially supported by ANID FONDECYT Regular Grant No. 1260479.
\end{acknowledgments}

\bibliography{biblio.bib}
\end{document}